\documentclass[pdflatex,sn-nature]{sn-jnl}
\usepackage{graphicx}
\usepackage{amsmath,amssymb,amsfonts}
\usepackage{xcolor}
\usepackage{textcomp}
\usepackage{booktabs}
\usepackage{siunitx}
\usepackage{lineno}
\setcitestyle{super,open={},close={}}

\begin{document}

\title[Hollow-core fibre optical parametric oscillators]{Hollow-core fibre optical parametric oscillators}

\author[1]{\fnm{Abdelrahman} \sur{Almeghari}}
\author[2]{\fnm{Ian A.} \sur{Davidson}}
\author[2]{\fnm{Francesco} \sur{Poletti}}
\author[1]{\fnm{John C.} \sur{Travers}}
\author*[1]{\fnm{Federico} \sur{Belli}}\email{f.belli@hw.ac.uk}

\affil*[1]{\orgdiv{Institute of Photonics and Quantum Sciences}, \orgname{Heriot-Watt University}, \orgaddress{\city{Edinburgh}, \postcode{EH14 4AS}, \country{United Kingdom}}}

\affil[2]{\orgdiv{Optoelectronics Research Centre}, \orgname{University of Southampton}, \orgaddress{\city{Southampton}, \postcode{SO17 1BJ}, \country{United Kingdom}}}

\abstract{Optical parametric oscillators generate tunable coherent light where lasers cannot, but in crystals and solid-core fibres the material fixes the dispersion, walk-off limits the interaction length and two-photon absorption and damage cap the intensity, most severely toward the ultraviolet. Here we embed a gas-filled hollow-core antiresonant fibre as the gain medium in a synchronously pumped cavity. The dispersion is set by the gas pressure, only the signal is resonant, and four-wave mixing generates an idler above the pump frequency as well as a signal below it. Oscillation builds from quantum noise at $\sim$100~kW peak power, nearly an order of magnitude below single-pass operation in the same fibre, and the intracavity conversion reaches 35\% at twice the threshold. Pressure and cavity length tune the output across 440--580~nm. The oscillator delivers 56~fs pulses, six times shorter than the pump, and, once gain-clamped, 0.2\% pulse-to-pulse fluctuations, five times below the pump. It sustains oscillation with 0.005\% of the signal fed back, so a low-finesse cavity suffices. The same physics, scaled through gas and core size, extends to the deep ultraviolet and the mid-infrared.}

\keywords{Optical Parametric Oscillator, Gas-Filled Hollow-Core Fibre, Tunable Light Source, Anti-Resonant Hollow-Core Fibre.}

\maketitle

\section{Introduction}

Nonlinear optics advances through the interaction of light with new materials, geometries or concepts. The discovery of birefringent phase matching in crystals enabled a new generation of frequency conversion, optical fibres drastically lowered the threshold for spectral broadening and pulse compression, and feedback turned single-pass parametric gain into a synchronously pumped optical parametric oscillator. Here we embed a gas-filled hollow-core fibre in a cavity, and obtain a fibre parametric oscillator whose characteristics differ fundamentally from those of crystal-based or solid-core fibre oscillators. One difference is visible at once. Through four-wave mixing it converts the pump upward in frequency as well as downward, so its output lies on both sides of the pump, where a second-order crystal parametric oscillator converts only downward.

Optical parametric oscillators (OPOs) are indispensable tools in nonlinear optics, enabling coherent light generation across spectral regions inaccessible to conventional lasers, with applications spanning molecular spectroscopy, quantum optics, ultrafast science~\cite{Harris1969-so, Reid2011-rp} and, more recently, optical computing~\cite{Marandi2014-np, Inagaki2016-sci}. Crystal-based OPOs, leveraging materials such as periodically poled lithium niobate~\cite{Powers1998-nx, Burr1997-te} and $\beta$-barium borate~\cite{Gale1995-lg, Lang2012-ut}, benefit from high nonlinear coefficients and mature fabrication. Yet, in the femtosecond regime their reach is set by the material: group-velocity mismatch limits the usable crystal length and forces a trade-off between gain bandwidth and conversion efficiency, so gain must be recovered with intensity, and toward the ultraviolet two-photon absorption caps that intensity~\cite{Li2025-oe, Ou2025-aps, Kang2022-lsa}. Fibre parametric oscillators trace to the synchronously pumped modulation-instability laser of Nakazawa, Suzuki and Haus~\cite{Nakazawa1988-pra, Nakazawa1989-jqe, Suzuki1989-ol}, and solid-core fibre OPOs~\cite{Sharping2002-yh, Marhic2007-jb, Gottschall2015-zn, Gottschall2017-qj} offer improved thermal management and higher repetition rates. Still, they are constrained by material absorption and limited dispersion engineering, particularly in the ultraviolet and mid-infrared. Microresonator-based Kerr OPOs provide compact cavity enhancement in chip-integrated formats~\cite{Kippenberg2011-hm, Marty2021-tz, Sayson2019-np, Perez2022-nc, Stone2022-pra, Yang2016-ey}, but resonate the pump itself, and so require it to be held on resonance, and remain limited in output power. A fundamental limitation shared by all these solid-state platforms is that the nonlinearity and dispersion of the medium are inherently fixed, thereby restricting the accessible spectral range and necessitating crystal-angle or pump-wavelength tuning to adjust the output.

Gas-filled hollow-core antiresonant fibres (ARFs) offer a distinct alternative. By confining light within a hollow core filled with a nonlinear gas, they provide low-loss guidance, high damage thresholds and, above all, a nonlinearity and dispersion tunable through the choice of gas species and pressure~\cite{Russell2014-ag, Debord2019-st}. Their thermal and mechanical stability has made them the reference cavity of self-injection-locked lasers~\cite{Feng2024-rf, Ding2025}. Single-pass operation in such fibres has yielded supercontinuum generation extending to the deep and vacuum ultraviolet~\cite{Belli2015-tt}, dispersive-wave emission~\cite{Joly2011-gi}, extreme pulse compression \cite{Balciunas2015-vb}, and tunable ultraviolet sources for spectroscopy~\cite{Bromberger2015-ti, Kotsina2019-sn}. Their record-breaking low loss \cite{Petrovich2025, Osorio2023-es} and tolerance to bending~\cite{Belardi2014-gn} permit very long interaction lengths in compact coiled geometries. They have been incorporated into bulk OPOs as passive feedback elements~\cite{Wu2023-dg} and laser oscillators for dispersion management~\cite{Yan2025-my}. However, in prior work, ARFs have served either as a single-pass converter---requiring high peak powers and offering limited tunability---or as a passive cavity element; they have not been used as the parametric gain medium. Moreover, single-pass sources such as supercontinua distribute energy over a broad spectrum, limiting the spectral brightness available at any given wavelength. An OPO, by contrast, concentrates pump energy into a narrow, tunable output band, delivering substantially higher spectral power density.

Here, we use a gas-filled ARF as the gain medium in a synchronously pumped OPO for the first time, creating what we term a hollow-core fibre OPO (HOPO). By embedding the fibre inside an optical cavity, stable parametric oscillation builds up directly from quantum noise at pump powers nearly an order of magnitude below single-pass operation in the same fibre, and at intensities two orders of magnitude below those of other single-pass gas-based converters. We demonstrate tunable output across 440--500~nm and 540--580~nm, an oscillation threshold of $\sim$100~kW peak power, intracavity conversion efficiencies up to 35.3\% at about twice that power, output pulses of 56~fs---six times shorter than the pump and with undiminished peak power---and, in saturated operation, pulse-to-pulse energy stability of 0.2\%, five times better than the driving laser. This platform opens a route to compact, wavelength-agile light sources from the deep ultraviolet to the mid-infrared.

\section{Results}\label{Results}
\begin{figure}[th!]
\centering
\includegraphics[width=\textwidth]{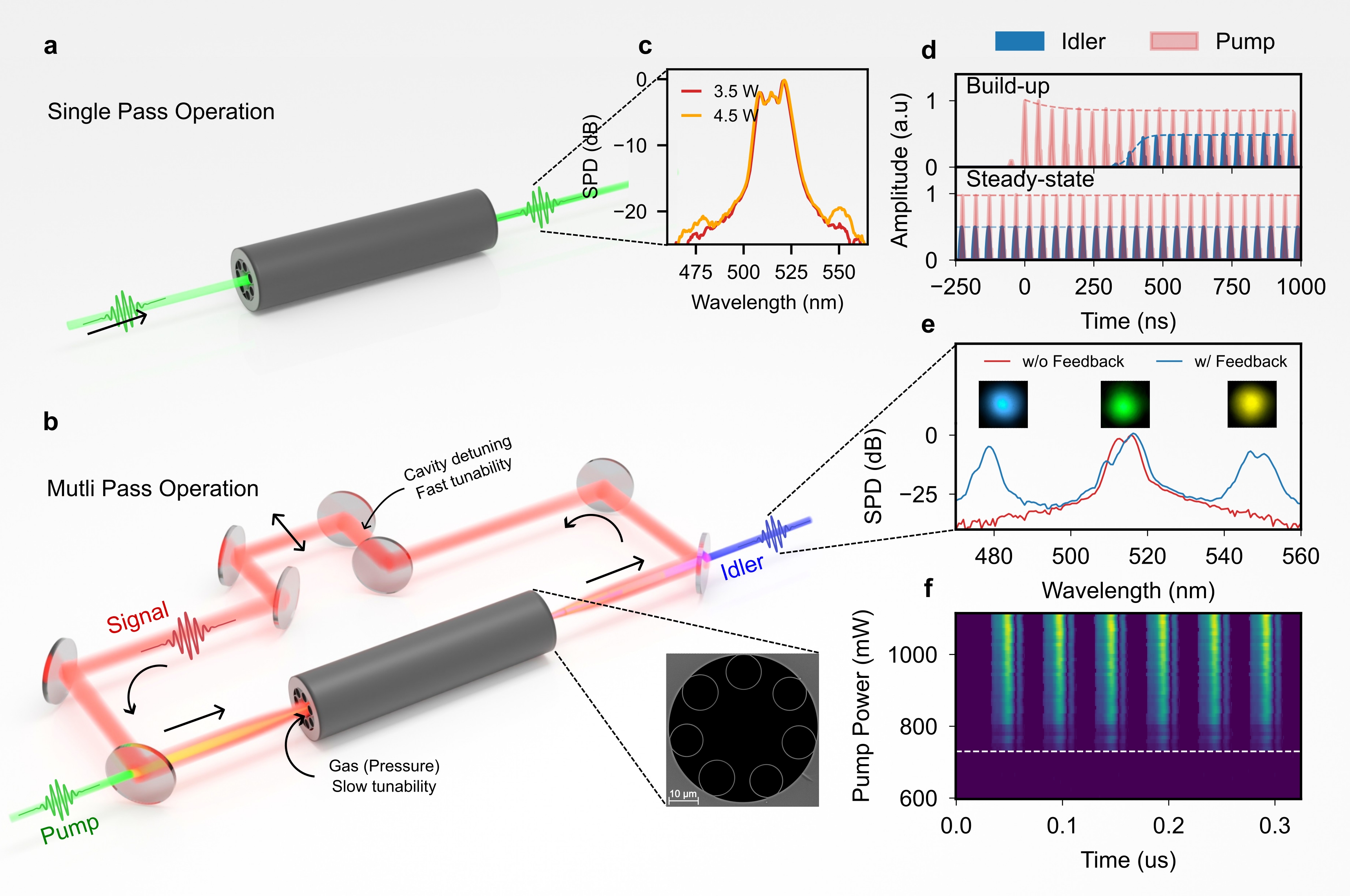}
\caption{\textbf{a,} Single-pass nonlinear optics in a gas-filled antiresonant fibre compared with \textbf{b,} multipass nonlinear optics with cavity feedback (see Supplementary Section~S1 for the full setup). \textbf{c,} Output spectral power density in a single pass operation. \textbf{d,} Experimental build-up time. Amplitude of the input pump and output idler pulse train as a function of time; the constant spacing of 48.7~ns corresponds to the round-trip time and repetition rate of the pump laser. A steady state idler output is reached within a microsecond build-up time. \textbf{e,} Spectral power density of the pump, idler, and signal at steady state inside the cavity, with insets showing the beam profiles in real colour. The red trace corresponds to blocked signal feedback; the blue trace is with feedback. \textbf{f,} Output pulse-train energy as a function of acquisition time and input pump power. Above 730~mW of pump power (white dashed line), the cavity oscillates and overcomes cavity losses, forming a stable pulse train. The colour map shows the increase in energy in the output idler band as the pump power increases in the steady state.}\label{Fig1}
\end{figure}

Figure~\ref{Fig1} compares single-pass and cavity-enhanced operation of a gas-filled ARF. We used 9~m of a 26~\textmu m-core ARF with a wall thickness of 348~nm~\cite{Numkam_Fokoua2023-ho, Vincetti2016-yw}, pumped in the visible at 515 nm in the second antiresonant transmission window (see Materials and methods). When the fibre is placed inside a cavity that feeds back a portion of the generated signal, the circulating field experiences parametric gain at every round trip, building up coherently from noise until gain saturation establishes steady-state oscillation (Fig.~\ref{Fig1}d). This cumulative amplification lowers the threshold for nonlinear conversion by nearly an order of magnitude compared with single-pass operation. With cavity feedback, two parametric sidebands appear symmetrically in frequency around the pump---the signal $\omega_s$ and idler $\omega_i=2\omega_p - \omega_s$---at pump powers where no spectral features are observed in single-pass (Fig.~\ref{Fig1}e). Under the same conditions without feedback, the parametric sidebands become detectable (20~dB below the pump level, Fig.~\ref{Fig1}c) only above $\sim4.9~\mathrm{W}$ ($229~\mathrm{nJ}$), nearly an order of magnitude above the $\sim0.73~\mathrm{W}$ threshold for cavity oscillations (Fig.~\ref{Fig1}f and Supplementary Section~S6). More broadly, the pump intensity in our experiment (tens of GW/cm$^2$) is about two orders of magnitude lower than that used in other gas-based platforms for wavelength conversion, such as four-wave mixing~\cite{Belli2019-po} and dispersive-wave generation~\cite{Belli2015-tt, Sabbah2024-ug, Xiong2021-di}, yet delivers high conversion efficiency.

The fibre defines the phase-matching landscape, and the cavity selects which wavelength within it oscillates. In single-pass operation, the generated sidebands follow the instantaneous parametric gain of each pump pulse without any feedback. In the resonant configuration, only the signal is resonant with the cavity: it returns to the fibre input once per pump period and accumulates a round-trip spectral phase determined by the cavity. Each spectral component of the signal oscillates only if its total round-trip phase is a multiple of $2\pi$,

\begin{equation}
\Phi_{NL}\left(\omega_s\right)+\phi_{cav}\left(\omega_s\right)=2\pi m ,
\label{Eq:1}
\end{equation}

where $\Phi_{NL}$ is the nonlinear phase acquired by the signal in the fibre, $\phi_{cav}$ the linear round-trip phase of the fibre, the free-space path and the cavity optics, including their dispersion, and $m$ an integer labelling the longitudinal cavity mode; $\phi_{rt}=\Phi_{NL}+\phi_{cav}$ is the total round-trip phase. Equation~\eqref{Eq:1} is the resonance condition of a continuous-wave oscillator~\cite{Marhic2007-jb}. In pulsed operation, the signal must additionally return in synchronism with the pump: the round-trip time of a wave packet centred at $\omega_s$, $T_g(\omega_s)=\partial\phi_{rt}/\partial\omega_s$ (the round-trip group delay), must equal the pump repetition period~\cite{Cheung1990-vx}. Changing the cavity length by a delay $\tau$ adds a linear spectral phase $-\omega_s\tau$ to $\phi_{cav}$ and shifts $T_g$ by $\tau$ for all wavelengths. Dispersion makes $T_g$ wavelength-dependent at the rate $\phi''_{rt}=\partial T_g/\partial\omega_s$, the round-trip group-delay dispersion, so synchronism is restored at a shifted central frequency $\Delta\omega_s\approx-\tau/\phi''_{rt}$ (refs.~\citenum{Cheung1990-vx},~\citenum{Edelstein1989-apl}). Femtosecond-scale changes of the cavity detuning $\tau$ therefore retune the output within the parametric gain band.

The pump power and gas-filling pressure determine the parametric gain in the fibre, which occurs only during the temporal overlap between the pump pulse and the circulating signal. This overlap defines the effective delay window over which the parametric gain can sustain oscillation and enable tuning. The build-up of the signal starts from quantum noise and requires several cavity round-trips before the intracavity field reaches steady state, as shown in Fig.~\ref{Fig1}d. Because of cavity losses, the gain must exceed the loss at each round-trip to observe any build-up of signal power over multiple round-trips in the cavity. Fig.~\ref{Fig1}f shows the signal pulse train in the cavity as a function of pump power ($\propto$ single pass gain). Above a threshold of $\simeq 730~\mathrm{mW}$ of pump power, the gain overcomes the losses in the cavity, and a stable train of signal pulses appears in the cavity. Near threshold, at 760~mW, about 28 consecutive pump pulses ($\sim$1.4~\textmu s at 20.55~MHz) are needed; at 900~mW around 15 ($\sim$0.73~\textmu s); at 1.45~W only 5, a build-up time of just $\sim$240~ns (Fig.~\ref{Fig1}d; see Supplementary Section~S6). Because a wavelength change requires the new spectral component to be amplified from noise while the previous one decays through the lossy cavity within a few round trips, these build-up times bound the attainable wavelength-switching time to the microsecond range, without mechanical wavelength-selection elements.

\begin{figure}[tb]
\centering
\includegraphics[width=\textwidth]{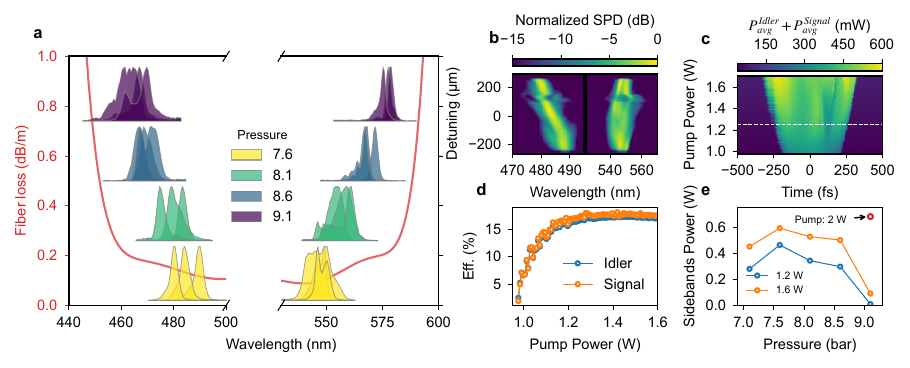}
\caption{\textbf{a,} Output spectra for different cavity detunings and gas pressures. The fibre loss spectrum is shown in red. \textbf{b,} Spectral evolution of the idler and signal during a cavity-delay scan at 7.6~bar, shown on a logarithmic scale; the pump power used for this scan is marked by the dashed line in \textbf{c}. The delay was scanned continuously without re-optimisation between delay points, aside from a waiting time of 1 ms at each point before acquisition. \textbf{c,} Idler and signal intracavity powers as a function of cavity detuning and input pump power. \textbf{d,} Pump-to-idler/signal conversion efficiency at 7.6~bar for an idler at \SI{485}{\nano\meter} and signal at \SI{545}{\nano\meter}. \textbf{e,} Combined idler and signal average power for two pump powers at different argon pressures; the red marker indicates the measured power at 2~W pump power and 9.1~bar pressure.}\label{Fig2}
\end{figure}

\subsection{Slow and fast tunability}\label{Results slow and fast tunability}

The HOPO output is tuned via two complementary mechanisms: the cavity length provides fast tuning, while the gas pressure offers slower but broader spectral control. By combining both, the output was tuned across the idler band from 440 to 500~nm and the signal band from 540 to 580~nm (Fig.~\ref{Fig2}a); the interval around the pump is excluded by the pump--signal combiner edge. Detuning the cavity length changes $\tau$ and hence the central wavelength at which synchronism is met, enabling rapid wavelength tuning within the parametric gain bandwidth. This cavity--delay tuning mechanism is illustrated in Fig.~\ref{Fig2}b, which shows the signal and idler spectral evolution during a continuous scan of the cavity length at 7.6~bar, without re-optimisation between cavity detunings.

At the same argon pressure, calibrated intracavity spectra were recorded as the pump power and cavity detuning were scanned (Fig.~\ref{Fig2}c). The combined signal-plus-idler intracavity power reached a maximum of 600~mW at a pump power of 1.7~W, corresponding to an intracavity (signal-plus-idler) conversion efficiency of 35.3\%. Similar conversion efficiencies were obtained at lower pump powers; for example, 35\% was measured for an idler at \(\sim\)\SI{485}{\nano\meter} (\(\sim\)\SI{545}{\nano\meter} signal) using an average input power of only \(\sim\)\SI{1.25}{\watt} as shown in Fig.~\ref{Fig2}d. In the current demonstration, we coupled out \(\sim\)90\% of the generated idler power. The extracted fraction was limited by the transmission of the off-the-shelf filters used in this work. Although the HOPO was mainly configured to extract only the idler, the signal could also be extracted at the cost of proportionally higher pump powers and cavity losses (see Supplementary Section~S6). With detuning, the oscillating wavelength shifts within the parametric gain bandwidth while the effective gain, set by the pump--signal temporal overlap, is reduced at large delays, requiring higher pump power for comparable efficiency (Fig.~\ref{Fig2}c).

The pressure dependence of the maximum intracavity signal-plus-idler power is summarised in Fig.~\ref{Fig2}e, which shows the maximum power reached at each pressure for two fixed pump powers. At these pump powers, the highest signal-plus-idler powers were measured at \SI{7.6}{\bar} for an oscillating signal centred around \(\sim\)\SI{545}{\nano\meter} at the lowest cavity round-trip loss (see Supplementary Section~S6). Moving away from this pressure shifts the oscillating signal towards bands of higher loss, on the short-wavelength side toward the pump--signal combiner edge, and on the long-wavelength side toward the edge of the guidance band of the fibre (red curve in Fig.~\ref{Fig2}a). Higher losses raise the oscillation threshold and the required pump power. At \SI{9.1}{\bar}, the oscillations were observed above 1.5~W and start to saturate at powers $\gtrsim$\SI{2}{\watt}.

\subsection{Pulse duration and stability}\label{Pulse duration and stability}

\begin{figure}[tb]
\centering
\includegraphics[width=3.3in]{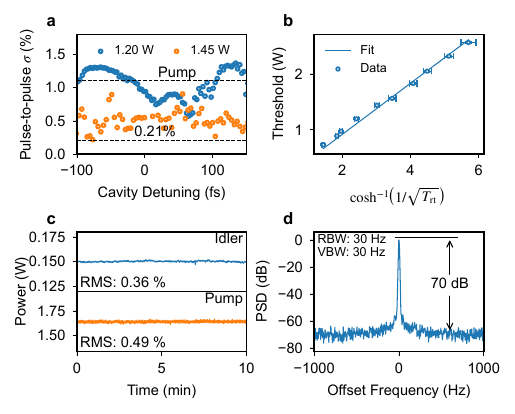}
\caption{\textbf{a,} Pulse-to-pulse power fluctuations of the idler for different cavity detunings, in the low-conversion regime at 1.2~W and well below 1\% (down to 0.2\%) in the high-efficiency and full saturation regime at 1.45~W. \textbf{b,} Oscillation threshold (average pump power) against $\mathrm{arccosh}(1/\sqrt{T})$ for ten feedback levels, $T$ being the total round-trip transmission at the oscillating wavelength, from 0.20 to $4.5\times10^{-5}$; the line is $P_{th} = A\,\mathrm{arccosh}(1/\sqrt{T})$ through the origin with $A = 458 \pm 5$~mW as the only fitted parameter (see Supplementary Section~S6 for further details). \textbf{c,} Idler power recorded over 10 minutes, demonstrating improved long-term stability compared to the pump.
\textbf{d,} Power spectral density of the idler output, exhibiting a signal-to-noise ratio of 70~dB.}\label{Fig3}
\end{figure}

In an OPO, the intracavity field builds up over many round-trips and the gain self-adjusts (gain clamping) above the oscillation threshold~\cite{Pakarzadeh2013-oc}. As discussed in Sec. \ref{Results} and shown in Fig. \ref{Fig2}d, the HOPO approaches this gain-clamped regime at higher pump power \(\sim\)\SI{1.45}{\watt}, while operation at 1.25 W remains below full saturation for most cavity delays. In the saturation regime, the cavity stabilizes the parametric interaction, reducing the output's sensitivity to pump-induced fluctuations. Our free-running HOPO, driven by a commercial pump laser with 1.1\% pulse-to-pulse energy fluctuation (indicated by the black dashed line), reduces the output idler fluctuations to as low as 0.2\%---a fivefold improvement (Fig.~\ref{Fig3}a), in contrast to the noise amplification characteristic of single-pass sources in which modulation instability seeds the process from noise, such as supercontinua~\cite{Corwin2003-pl, Adamu2020-if}. Below saturation, at 1.2~W, the idler fluctuations are 1.5\%, above the pump's own 1.1\%: the unclamped oscillator transfers pump noise with gain, as a single-pass source does. The strongest reduction in fluctuations is observed in the high-efficiency regime, where the oscillator operates in saturation across a wide range of cavity detuning: the gain is clamped to the round-trip loss, so the idler energy responds only weakly to the pump energy. Long-term stability is also enhanced (Fig.~\ref{Fig3}c), with an idler RMS of 0.36\% over 10 minutes against 0.49\% for the pump; residual drifts are limited mainly by slow variations in the pump repetition rate and environmental conditions (see Supplementary Section~S4) and, in principle, could benefit from the enhanced stability offered by the latest gas-filled anti-resonant fibres \cite{Feng2024-rf, Ding2025}. The output idler exhibits a signal-to-noise ratio in excess of 70~dB at 470~nm (Fig.~\ref{Fig3}d). Cross-correlation measurements between consecutive pump pulses revealed a timing jitter of only 5.7~fs, indicating a stable temporal overlap between the circulating signal and the incoming pump, even in a free-running configuration without any laser or cavity stabilization (see Supplementary Section~S4).

\begin{figure}[tb]
\centering
\includegraphics[width=3.3in]{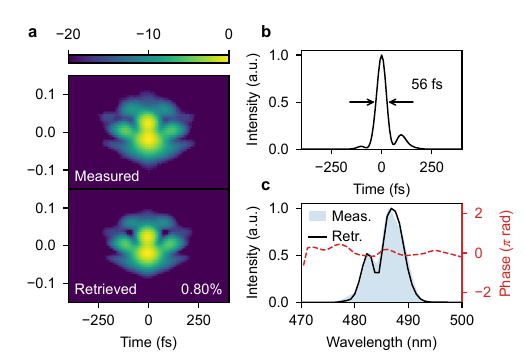}
\caption{\textbf{a,} Measured and retrieved SHG-FROG traces of the compressed idler at 7.6 bar argon, showing excellent agreement between experiment and reconstruction. \textbf{b,} The retrieved temporal profile corresponds to a 56 fs pulse, $\sim$ 6 times shorter than the 320 fs pump. The measurement was performed in the high-efficiency regime (205 mW extracted idler power at 1.25 W pump, corresponding to 157 kW peak power, comparable to the pump). \textbf{c,} Measured and retrieved fundamental.}\label{Fig4}
\end{figure}

The HOPO produces a chirped idler output owing to the absence of intracavity dispersion management. An external prism compressor was used to compensate for this chirp (see Supplementary Section~S8). The optimization used a fast autocorrelator; SHG-FROG measurements then retrieved the full temporal profile and spectral phase.
Figure~\ref{Fig4} shows the shortest compressed idler pulse obtained at 7.6~bar. The measured pulse duration of 56~fs is six times shorter than the 320~fs pump. At this operating point, the extracted idler average power was 205~mW for 1.25~W of pump input (an extracted-idler conversion efficiency of 16.4\%), yielding an idler output peak power of 157~kW, 93\% of the 168~kW pump input peak power. Shorter visible pulses have been obtained from crystal OPOs using intracavity dispersion control~\cite{Gale1995-lg}; here no intracavity dispersion management is used: the oscillating bandwidth develops within the parametric gain band and is selected by the cavity, and the pulses compress externally to 56~fs at 100-kW-class peak power. The spectral bandwidth and phase of the generated pulses result from the combined action of the parametric gain dynamics, the dispersion accumulated in the fibre and cavity optics, and the group-velocity mismatch between pump, signal and idler over the fibre length. The pulses therefore exit the cavity strongly chirped but can be externally compressed with a prism compressor. Autocorrelation measurements at higher gas pressures yielded even shorter traces: at 9.1~bar, the estimated pulse duration reached approximately 42~fs, corresponding to a compression factor exceeding 7$\times$ relative to the pump (see Supplementary Section~S8), although with a larger pedestal.

\subsection{Loss tolerance}\label{Results loss tolerance}
In any oscillator the balance of gain and loss sets the dynamics: oscillation starts when the single-pass gain equals the round-trip loss, and above threshold the circulating field grows until the saturated gain clamps to that loss~\cite{Yariv1966-qe, Harris1969-so}. For a singly resonant parametric oscillator this fixes the threshold pump energy through the fraction $T$ of the signal returned per round trip, $E_{th} \propto \mathrm{arccosh}(1/\sqrt{T})$ (ref.~\citenum{Cheung1990-vx}), so the loss a cavity tolerates measures the gain its medium provides. Spectrally resolved measurements of the intracavity signal (see Supplementary Section~S6) revealed round-trip losses in excess of 70\% across the 540--590~nm signal band,
yet the oscillator ran with standard commercial optical components, indicating that only a small fraction of the generated light is required for feedback, while the remainder is extracted.

The pressure series already shows this. At 9.1~bar the signal sits at the long-wavelength edge of its band, close to the fibre resonance, where the round-trip loss is higher (see Supplementary Section~S6); the oscillation threshold rose from 730~mW to $1.60 \pm 0.02$~W, and the idler compressed to approximately 42~fs against 56~fs at 7.6~bar (see Supplementary Section~S8).

Pressure, however, changes the phase matching as well as the loss, and the dispersion near the edge of the transmission window perturbs it further, so this point mixes several effects. To isolate the loss, under otherwise identical conditions at 7.6~bar, we inserted calibrated neutral-density filters into the feedback path, reducing the round-trip feedback in ten steps from 0.20 to $4.5\times10^{-5}$, where $T$ is the total round-trip transmission at each point's oscillating wavelength: the filter transmission times the measured cavity return fraction (see Supplementary Section~S6). The oscillator ran at every step. The threshold pulse energy rose from 36~nJ to 125~nJ, a factor of 3.5, and over almost four decades in feedback it follows the threshold law above with a single fitted constant, $E_{th} = A\,\mathrm{arccosh}(1/\sqrt{T})$ with $A = 458 \pm 5$~mW of average pump power (Fig.~\ref{Fig3}b; see Supplementary Section~S6).
The oscillating bandwidth is set by the pump power above threshold rather than by the feedback: compared at the same pump power above threshold, the idler spectra of three cavities with 20\%, 3\% and 0.4\% feedback fall on a single curve, from 4.4~nm at 0.1~W above threshold to 6.7~nm at 0.6~W above threshold (see Supplementary Section~S8). Lowering the feedback raises the threshold, so at the point of maximum conversion the idler bandwidth is slightly narrower (transform limit 53~fs at 0.4\% feedback against 45~fs at 20\%) but the conversion is unchanged at 14\%. Because the lossier cavity requires higher pump power, it delivers more idler power, 0.29~W at 0.4\% feedback against 0.20~W at 20\%.
The same law runs the other way: a cavity returning 90\% of the signal would oscillate at about 8~nJ, four times below the present threshold and within reach of a standard femtosecond oscillator.

\section{Discussion}\label{outlook}

We have demonstrated a hollow-core fibre optical parametric oscillator, a new class of tunable light source in which a gas-filled antiresonant fibre serves as the nonlinear gain medium inside an optical cavity. Its output is tunable across two visible bands, six times shorter than the pump, and, in saturation, five times more stable than the driving laser, and that is free-running: cavity and laser feedback would improve it further.

Only the generated signal field is resonant. The synchronous pump propagates through the fibre in a single pass and a fresh pump pulse enters on every round trip, so no interferometric pump--cavity stability is required---in contrast to Kerr microresonators~\cite{Pasquazi2018-rb, Kippenberg2011-hm}. Because the gas pressure tunes the zero-dispersion wavelength relative to the pump, the HOPO can operate in either the normal or anomalous dispersion regime without changing the pump wavelength, a flexibility unavailable in solid-state OPOs. The HOPO thus operates as a synchronously pumped modulation-instability laser~\cite{Nakazawa1988-pra, Nakazawa1989-jqe, Suzuki1989-ol, Haelterman1992-db}, distinct from the coherently driven passive-cavity instability that underlies Kerr microcombs~\cite{Haelterman1992-ol}, and to our knowledge the first such laser in a gas, with the dispersion regime selected by pressure.

The oscillator thus runs on 0.005\% of its signal. Reducing the feedback to this level raises the threshold by a factor of 3.5, following $\mathrm{arccosh}(1/\sqrt{T})$ throughout, while the oscillating bandwidth does not broaden---at the point of maximum conversion it narrows slightly, the supported duration lengthening from 45 to 53~fs---and the conversion is unchanged at 14\%, the lossier cavity reaching it at a higher pump power and delivering proportionally more idler power; any coating, filter or fibre loss that the pump budget allows is therefore admissible.
This insensitivity to the feedback level, noted for fibre-feedback and extended-cavity crystal OPOs running on a few percent of the signal~\cite{Sudmeyer2001-ol, Lamour2009-oe, Jin2013-oe}, here extends over almost four orders of magnitude in feedback fraction, and follows from the high single-pass parametric gain available in the gas-filled fibre. The resulting low cavity finesse relaxes design constraints.
Without intracavity dispersion control the oscillator delivers these bandwidths as chirped pulses, which compress externally; equivalently, the demonstrated loss budget also covers the intracavity dispersion-control optics that would deliver them compressed directly.

The same loss budget sets the route to fast wavelength switching. After a change of cavity delay, oscillation at the new wavelength develops within the measured build-up of 5--28 round trips (0.24--1.4~\textmu s, depending on pump energy), and the loss budget comfortably absorbs an intracavity acousto-optic tunable filter, which---combined with this build-up---defines a clear route to microsecond-range, random-access wavelength switching. Such switching could replace acousto-optic tunable filters in hyperspectral imaging \cite{Fang2024-ei}, and may be relevant to in-line scatterometry \cite{Madsen_2016} for fast metrology of modern nano-textured semiconductors, as well as to real-time spectroscopy \cite{Truong2013-dh}.

The system offers considerable flexibility for scaling, through three parameters that can be set separately: the fibre length, the core size and the spectral band.

Fibre length sets the gain and its bandwidth. Because the group-velocity mismatch between pump and signal in the gas-filled fibre is small (tens of femtoseconds per metre, see Supplementary Section~S5), the walk-off that limits short-pulse crystal OPOs to millimetre lengths reaches one pump duration only over the full 9~m here, and the length becomes a design parameter rather than a constraint.
At a fixed pressure and pump power the gain grows with the length $L$ and its bandwidth narrows. A longer fibre therefore lowers the threshold and narrows the band, suiting Raman-based microscopy~\cite{Braddick2025-pw} alongside ultrafast microscopy~\cite{Gross2023-oq}; a shorter fibre at higher pump peak power, at fixed $\gamma P_0 L$, broadens the band roughly as $1/L$ and shortens the pulses, suiting multi-photon microscopy \cite{Wu2021-yu} and time-resolved spectroscopy~\cite{Maiuri2019-jacs}. Length also enters the wavelength tuning by cavity delay, but only through its range. The wavelength tuning speed, $\Delta\omega_s \approx -\tau/\phi''_{rt}$, is set by the round-trip dispersion, a cavity property that the loss budget leaves free to choose; the wavelength range is set by the delay window over which signal and pump overlap, the pump duration plus the walk-off along the fibre, and bounded by the gain band. A longer fibre widens that window while narrowing the band that bounds it.

Core size sets the threshold. The threshold series measures the effective nonlinearity of the fibre directly: with $E_{th} \propto \mathrm{arccosh}(1/\sqrt{T})$, the nonlinear phase at threshold is $\gamma_{\mathrm{eff}} P L = \mathrm{arccosh}(1/\sqrt{T})$, equal to 1.45 at the 20\% feedback of the bare cavity and $\approx 3$ at the operating point, which gives $\gamma_{\mathrm{eff}} L = (1.5$--$1.6)\times10^{-5}$ per watt of pump peak power. This is about half the net value for the gas, because pump and signal walk off along the 9~m and interact effectively over only part of the length ($L_{\mathrm{eff}} \approx 0.5$--$0.8\,L$) (see Supplementary Section~S5).
Since $\gamma_{\mathrm{eff}} L \propto pL/A_{\mathrm{eff}}$, holding the pressure--length product and the peak intensity fixed keeps this phase, and the threshold peak power then scales with the core area and linearly with the pump wavelength. Scaling the 26~\textmu m core to 6~\textmu m at fixed $pL$ (48~cm of fibre at about 140~bar of argon) lowers the threshold peak power by the area ratio, from $\sim$100~kW to about 5~kW at 515~nm, within reach of compact commercial laser oscillators. At the current 20.55~MHz repetition rate the HOPO already delivers the spectral power density argued for in the Introduction, 65~mW/nm intracavity, and $10^{10}$ photons per pulse ($10^{17}$ per second); a higher repetition rate with a proportionally shorter cavity would scale the average power at the same pulse energy.

The fibre dimensions set the spectral band. Scaling core and wall together translates the guidance window to shorter wavelengths (a structure scaled by 0.5 guides in the deep ultraviolet, Supplementary Section~S5), the pressure restores phase matching at the new pump wavelength, and the threshold falls with the core area; with the filling gas chosen accordingly, one design spans from the deep ultraviolet to the mid-infrared. Here we used an ARF whose second antiresonant window lies in the visible, with the pressure tuned to bring the zero-dispersion wavelength close to the 515~nm pump; the tunability was limited by the fibre resonance at the long-wavelength edge of the window. The scaling matters most in the ultraviolet, where the contrast with crystals sharpens.

Two-photon absorption and colour-centre formation confine ultraviolet-resonant crystal OPOs to nanosecond, low-repetition-rate operation~\cite{Li2025-oe, Ou2025-aps, Kang2022-lsa}, and group-velocity mismatch limits a 50~fs pulse near 300~nm to $\sim$0.2~mm of BBO, against metres of gas-filled fibre. The cavity optics must operate at the signal wavelength alone, while the idler, on the short-wavelength side of the pump and therefore deeper into the ultraviolet, leaves the cavity directly. Combined with the loss tolerance shown above, the poorer reflectivity and dispersion of ultraviolet optics then limit the HOPO far less than a crystal OPO, by design. Ultraviolet guidance has been demonstrated with thin-walled antiresonant fibres~\cite{Chen2025-oj, Davidson2023-eu, Mears2026} and with small-core designs~\cite{Xiong2021-di}, and ultraviolet generation in them, by dispersive-wave emission, four-wave mixing and supercontinuum, is established down to the deep and vacuum ultraviolet~\cite{Joly2011-gi, Belli2015-tt, Ermolov2015-di, Belli2019-po, Xiong2021-di, Adamu2020-if, Sabbah2024-ug, Sabbah2025-jg}. As the core shrinks the waveguide dispersion grows and is balanced by pressure, so phase matching and threshold both scale favourably towards shorter wavelengths, and a higher pump peak power would deliver tunable deep-ultraviolet femtosecond pulses at high repetition rate for label-free deep-ultraviolet microscopy \cite{McFarlane2025-uv} and spectroscopy \cite{Kotsina2019-sn} and, at shorter wavelengths, time-resolved photoemission \cite{Bromberger2015-ti, Peli2020-jn}.

This tolerance to loss opens new opportunities. An oscillator that operates with 0.005\% feedback leaves 99.995\% of the generated light outside the resonator, where signal and idler emerge together, synchronised, as a dual-colour output. Likewise it could accommodate intracavity modulators for gating and pulse shaping as readily as a tunable filter, or the intracavity network that time-multiplexed coherent Ising machines~\cite{Marandi2014-np, Inagaki2016-np, Inagaki2016-sci} and computing with nonlinear waves~\cite{Marcucci2020-prl, Chiavazzo2025-prl, Quinn2026-nc} require.

Parametric oscillation has been confined for sixty years to the materials that could host it. In a gas-filled fibre the dispersion is set by pressure, the pump makes a single pass, and a small fraction of the signal is enough to sustain oscillation. An oscillator built on these properties is tuned with a delay stage, switched within microseconds, carried into the ultraviolet by shrinking a fibre, and left free to explore intracavity optics, acousto-optic designs and networks that a conventional oscillator could not tolerate. Ultrafast spectroscopy, microscopy and metrology are moving to compact high-repetition-rate oscillators, and what they lack from those oscillators is tunable femtosecond light in the visible and the ultraviolet. The oscillator demonstrated here operates in the visible; the same physics and proven fibre guidance open it to the deep ultraviolet and the mid-infrared.

\section{Materials and methods}\label{Methods}

\subsection{Antiresonant fibre}\label{Methods Antiresonant fiber}
Light in ARFs is guided within broad transmission bands separated by narrow resonance bands, whose spectral positions are set by (refs.~\citenum{Numkam_Fokoua2023-ho},~\citenum{Vincetti2016-yw})
\begin{equation}
\lambda_{m} = \frac{2t}{m}\sqrt{n^2-1}
\end{equation}
where $t$ is the core-wall thickness, $n$ the refractive index of the glass, and $m$ the resonance order. The first antiresonant window ($m=1$) provides the broadest transmission band; thinner walls shift it toward shorter wavelengths. In our experiment, we used 9~m of a seven-capillary ARF with a 26~\textmu m core diameter and a wall thickness of 348~nm, coiled to fit within a compact footprint. The fibre was pumped in the second transmission window, demonstrating that efficient nonlinear interaction can be achieved beyond the fundamental band. 
Measured vacuum transmission through the full fibre length was 83\%, corresponding to a propagation loss of 0.08~dB/m and a coupling efficiency of 97.6\%. Further fibre characterization details are shown in Supplementary Section~S5.

\subsection{Pump source}\label{Methods Pump source}
The pump was derived from a 1030~nm, 450~fs laser oscillator operating at a repetition rate of 20.55~MHz. Frequency doubling was performed in a 5~mm-thick lithium triborate (LBO) crystal (3~$\times$~3~mm aperture) housed in a home-built temperature-stabilized oven at 50$^\circ$C ($\pm$0.01$^\circ$C). A two-lens telescope ($-$50~mm and 100~mm focal lengths) reduced the beam diameter by a factor of ten at the crystal, yielding 320~fs pulses centred at 515~nm with up to $\sim$60\% of the laser power. A half-wave plate and thin-film polarizer provided continuously variable power control. A second half-wave plate and polarizer placed after the crystal independently controlled the second-harmonic power. The beam was collimated with a 400~mm lens before entering the cavity. Further optical setup and pump source details are presented in Supplementary Sections~S1 and~S2. 

\subsection{Cavity design}\label{Methods Cavity design and losses}
The HOPO cavity consisted of two 550~nm short-pass edge filters that served as pump--signal combiners, transmitting the pump and reflecting the signal band. A 60~mm focal-length lens, mounted on an XYZ translation stage, coupled the pump into the fibre with a spot size optimized for the fundamental mode. After the fibre, a plano-convex lens of equal focal length collimated the output. A delay line with four mirrors---two mounted on translation stages, one manually controlled and one with piezoelectric actuation for fine cavity-length detuning---set the round-trip time to match the pump repetition period (48.7~ns). A 1~mm MgF$_2$ (z-cut) window provided outcoupling of a small fraction of the intracavity field for diagnostics. The remaining signal was reflected back into the fibre for the next round-trip.
Round-trip signal losses were determined by comparing the spectral power density reflected from the outcoupling window with and without cavity feedback, measured at low repetition rate (20~kHz, 700~nJ) to isolate the cavity loss from parametric gain. The measured loss ranged from 70\% to 100\% across the 540--590~nm signal band due to cavity optics and the fibre guidance band. Further details are presented in Supplementary Sections~S4, S6 and~S7.

\subsection{Temporal diagnostics}\label{Methods Temporal diagnostics}
Compressed pulse characterization was performed using second-harmonic-generation frequency-resolved optical gating (SHG-FROG) with a 10~\textmu m-thick BBO crystal. A home-built fast autocorrelator based on two-photon absorption (TPA) in a commercial SiC photodiode enabled rapid pulse-duration optimization ($\sim$5~s per 100-point trace) across the full tuning range without realignment. External chirp compensation was provided by a double-pass SF10 prism compressor with $\sim 10~\mathrm{cm}$ prism separation and adjustable insertion lengths. Further details are presented in Supplementary Section~S8.

\subsection{Data availability}
The data that support the plots within this paper and other findings of this study are available from the corresponding author upon reasonable request.

\backmatter

\bmhead{Supplementary information}
Supplementary information is appended to this preprint after the main text.

\textbf{Correspondence and requests for materials} should be addressed to Federico Belli.

\bibliography{HOPO_NP}

\bmhead{Acknowledgements}
F.B. is supported by the Royal Academy of Engineering under the Research Fellowship grant No. RF/202021/20/310, Royal Society (RGS/R1/221085) and research support from ASML Holding. I.A.D. is supported by the Optical Research Centre Advanced Fellowship. J.C.T. is supported by a Chair in Emerging Technologies from the Royal Academy of Engineering and by the Institution of Engineering and Technology (IET) through the IET A F Harvey Engineering Research Prize. 
The authors would like to thank Marcello Ferrera and Mohammed Sabbah for helpful discussions.

\bmhead{Author contributions}
F.B. conceived and led this work, proposed the initial theory and experimental design, and secured funding. F.B. and J.C.T. conceived and developed the initial idea. A.A. and F.B. contributed to the experimental implementation and refinements, data acquisition and analysis, and drafted the manuscript. F.P. led the ARF fabrication. I.A.D. and F.P. contributed to the ARF's fabrication and characterization. All authors contributed to the discussion of the results and the editing of the manuscript.

\bmhead{Conflict of interest}
F.B. and J.C.T. are inventors on a granted US patent (US 12,353,113) related to the work reported here. The other authors declare no competing interests.

\clearpage
\begin{appendices}
\renewcommand{\thesection}{S\arabic{section}}
\renewcommand{\thefigure}{S\arabic{figure}}
\renewcommand{\thetable}{S\arabic{table}}
\renewcommand{\theequation}{S\arabic{equation}}
\setcounter{section}{0}\setcounter{figure}{0}\setcounter{table}{0}\setcounter{equation}{0}
\section*{Supplementary information}

\section{Experimental setup }\label{Supplementary Experimental setup}

\begin{figure}[h!]
\centering
\includegraphics[width=0.95\textwidth]{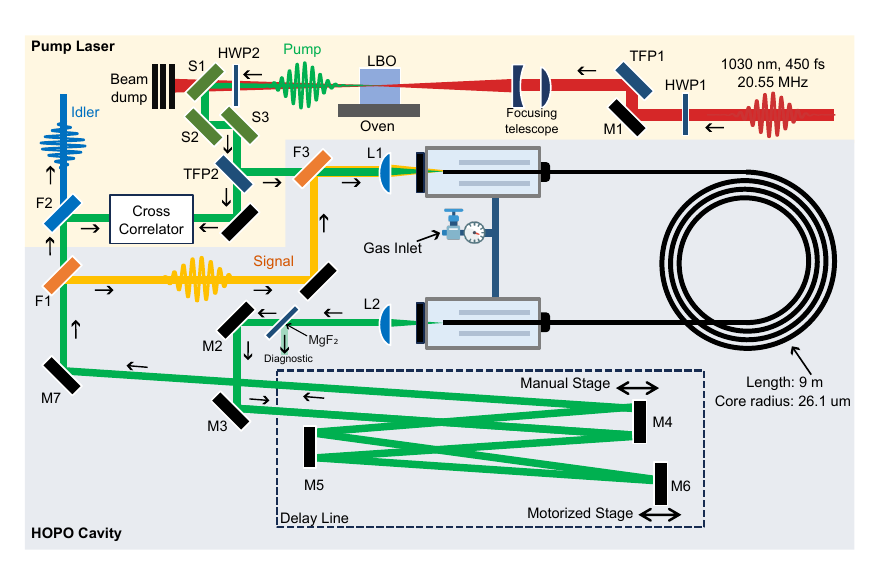}
\caption{Experimental setup of the hollow-core-fibre optical parametric oscillator (HOPO). The upper, light-yellow section shows the pump-generation stage, where pulses at 1030 nm are frequency-doubled in an LBO crystal to generate the 515 nm pump (green). The lower, light-blue section shows the HOPO cavity formed around a 9 m long hollow-core anti-resonant fibre and includes a free-space delay line to match the cavity round-trip time to the laser repetition rate and to provide fine cavity detuning. F1 and F3 reflect the signal (orange) back into the fibre, while F2 separates the idler (blue) from the pump and transmits the idler as the cavity output. The transmitted pump is directed to the cross-correlator for timing-jitter measurements. An MgF$_2$ window at the fibre output samples the cavity dynamics. HWP (half-wave plate); TFP (thin-film polarizer); M (mirror); L (lens).}
\label{fig:Setup}
\end{figure}

Our HOPO, shown in Fig.~\ref{fig:Setup}, starts with 450 fs long pulses centred at 1030 nm. These pulses undergo frequency doubling via a 5 mm-thick LBO crystal. A two-lens telescopic system was used to focus the beam onto the crystal, achieving a spot size of 200 \textmu m at the target. The second-harmonic (SH) beam is then separated from the input beam using three dichroic mirrors (S1, S2, and S3). A half-wave plate (HWP1) has been used alongside a thin-film polarizer (T1) to control the laser power. HWP1 is mounted on a motorized rotation stage enabling precise, remote adjustments to the laser power. Similarly, the SH power is controlled by using a half-wave plate (HWP2) and a thin-film polarizer (T2). The collimation of the SH beam was performed using a 400-mm focal-length lens. The cavity consists of a 550 nm short-pass filter used for pump incoupling and as a pump/signal combiner, transmitting the pump beam and reflecting the signal. The pump pulses are then focused by a 60 mm focal-length lens to maximize transmission in the fibre's fundamental mode. Moreover, the lens is mounted on an XYZ translation stage, allowing precise control over the focal point relative to the fibre input. The transmission of the fundamental mode through the fibre is 83\%. Using a plano-convex lens (L2) with the same focal length as the coupling lens (L1), the output beam is finely collimated. A couple of mirrors are then used to reflect the collimated fibre output beam toward the delay line, which consists of four mirrors (M3, M4, M5, and M6). M5 and M6 are mounted on stages. One stage (Stage 1) is manually controlled for coarse cavity detuning during alignment, while the other stage (Stage 2), featuring piezoelectric actuation, is used for fine detuning. In Fig.~\ref{fig:Setup}, F1 and F3 are 550 nm-short pass filters and are used to reflect the signal to be fed back again into the fibre, while the pump is transmitted through F1 and sent to a cross correlation and jitter measurements setup (discussed in Section~\ref{Supplementary Jitter}). A 500 nm short-pass filter (F2) was used to separate the idler from the pump, transmitting the idler as the cavity output. The filters used here are off-the-shelf components with a maximum transmission and reflection of approximately 90\%. To sample the cavity dynamics, a 1 mm z-cut MgF$_2$ window was utilized after L2. 

\section{Pump pulse characterization}\label{Supplementary Pump pulse characterization}
\begin{figure}[h!]
\centering
\includegraphics[width=\textwidth]{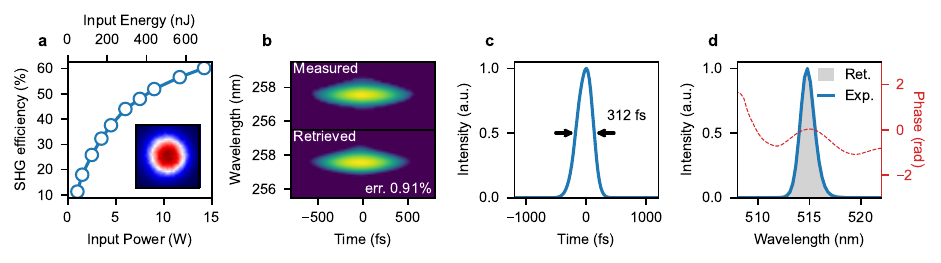}
\caption{\textbf{a,} Second harmonic conversion efficiency at 20.55 MHz repetition rates. The
inset shows the collimated SH beam profile. \textbf{b,} Measured and retrieved FROG traces on a linear colour-scale plot; \textbf{c,} reconstructed intensity and phase profile as a function of time. \textbf{d,} spectral intensity (line) and phase profile (dashed line) as a function of the fundamental wavelength compared to the fundamental spectrum (grey shaded).}\label{Pump}
\end{figure}

Frequency doubling of the laser fundamental was achieved using a 5-mm-thick Lithium Triborate (LBO) crystal with transverse dimensions of $3\times 3$ mm. Given the high sensitivity of LBO phase-matching to temperature, the crystal was housed in a custom-built oven. The oven operates at 50\,\textdegree C, matching the critical phase-matching temperature for frequency doubling. We achieved temperature stability of $\pm$0.01\,\textdegree C. To achieve a high conversion efficiency to the SH at laser pulse energies ($\sim$\textmu J), the laser beam size was optimized using a telescoping focusing system. We used a two-lens system (focal lengths of $-50$ mm and 100 mm) to achieve a 10-fold reduction in the laser beam diameter. Figure \ref{Pump}a shows the obtained SH conversion efficiency as a function of pump power/energy at 20.55 MHz repetition rate. This high efficiency was achieved while maintaining a good SH beam quality, as shown in the inset of Fig. \ref{Pump}a and high-coupling efficiency in the ARF. 

Pulse duration characterization is carried out with a home-built second-harmonic generation frequency-resolved optical gating (SHG FROG) using a 10~\textmu m-thick BBO crystal. Figure \ref{Pump}b shows the experimental and retrieved SHG-FROG traces with a retrieval error of 0.9\%. The retrieved electric field corresponds to a pulse duration of 312 fs as shown in Fig. \ref{Pump}. As shown in Fig. \ref{Pump}d, the reconstructed spectrum is in very good agreement with the measured spectrum. 

\section{SiC-based autocorrelation and jitter measurements}\label{Supplementary SIC-based autocorrelation and jitter measurements}

The SHG FROG technique enables robust reconstruction of the full intensity and phase profiles, but is slowed by the scanning delay and spectral acquisition time. In principle, SH autocorrelation measurements of the signal/idler with a photodiode or PMT would be faster. However, the nonlinear SH crystal requires precise alignment to achieve critical phase matching. Instead, we designed an autocorrelator based on two-photon absorption (TPA) in semiconductors \cite{Feurer1997-xu}. It provides polarization-insensitive, non-phase-matched detection and spans a broad spectral range, from half the semiconductor bandgap to the full bandgap. This approach enables faster recording of autocorrelation traces without realignment when tuning the central wavelength of the characterized idler pulses.

\begin{figure}[tbh]
\centering
\includegraphics[width=0.95\textwidth]{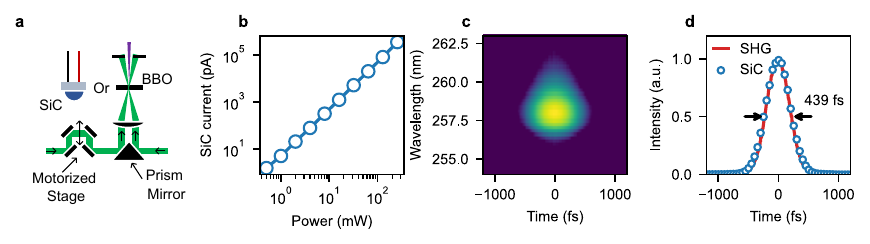}
\caption{\textbf{a,} Cross-correlator setup schematic. \textbf{b,} Log-log plot of measured SiC photocurrent against incident 515 nm power. \textbf{c,} SHG cross-correlation spectral trace. \textbf{d,} Comparison of SiC and SHG cross-correlation signal traces.}\label{Xcorr}
\end{figure}

In our HOPO, we used a commercial SiC based UV photodiode (SG01S–18, area of $0.06~ \mathrm{mm}^2$) with a peak response at 280 nm and a linear spectral bandwidth from 210 nm to 380 nm and therefore were blind to one-photon absorption for the idler spectral band and sensitive to the two-photon response in the region of 420--780~nm. Initially, we measured the power dependence of the average photocurrent in the SiC photodiode under irradiation by the SHG at 515 nm and 20.55 MHz, with an average power ranging from 0.5 mW to 256 mW. The slopes of the linear fit in the double-logarithmic plot (shown in Fig.~\ref{Xcorr}b) demonstrate a quadratic response over the range of the incident powers, as expected by a second-order process, i.e., TPA. To validate the SiC-based autocorrelation method, we integrated a SiC photodiode into our cross-correlator, which was designed to find the zero-delay position between pump and signal pulses and to measure pulse-to-pulse jitter. In the cross-correlator setup, shown in Fig.~\ref{Xcorr}a, two consecutive pulses from before and from after the cavity are focused on the crystal/SiC photodiode. The cross-correlator is designed such that, when these consecutive pump pulses overlap in both time and space at the focal point, the returning signal in the HOPO aligns precisely with the incoming pump pulse entering the cavity.

Initially, we placed a 100-\textmu m-thick BBO SHG crystal at the overlap position of the cross correlator and recorded the filtered SHG signal as a function of pulse delay, as shown in Fig.~\ref{Xcorr}c. The cross-correlation trace was then measured using a SiC photodiode connected to a picoammeter to record the induced current as the relative position of the two pulses was varied. The induced current in the photodiode is proportional to the combined intensity of both pulses. When the pulses overlap spatially, the intensity is twice that of a single pulse, $I = 2I_{0}$. If they overlap in both time and space, interference occurs, and their electric field add up, resulting in four times the intensity of a single pulse $I = (E_{0}+E_{0})^2 = 4I_{0}$. A comparison of the cross-correlation traces obtained using both methods is shown in Fig.~\ref{Xcorr}d, demonstrating good agreement between the two. This experiment was conducted at low pump power, with the fibre evacuated to minimize nonlinearity in the cavity.

\section{Jitter: cross-correlation measurements}\label{Supplementary Jitter}

\textbf{Pulse-to-pulse fluctuations (Fig.~3a,c of the main text).} The pulse-to-pulse energy fluctuations of the idler and of the pump were measured with an amplified silicon photodiode (Thorlabs PDA10A2, 150~MHz bandwidth) followed by a 50~MHz low-pass filter and a digitising oscilloscope sampling at 1~GS/s, recording the peak of each pulse over 1~ms per point ($\sim$20\,000 consecutive pulses); the fluctuation is the standard deviation of the peak values divided by their mean. Pump and idler were recorded with the same detector chain and settings, the pump before the fibre input as a function of pump power, the idler at fixed pump power as a function of cavity delay. This is a standard peak-picking measurement, and its absolute value depends on the detection bandwidth and on the sampling of the oscilloscope~\cite{Natile2025-oe}; the ratio of idler to pump fluctuations, measured identically, is the quantity the comparison in the main text rests on.

\begin{figure}[tb]
\centering
\includegraphics[width=\textwidth]{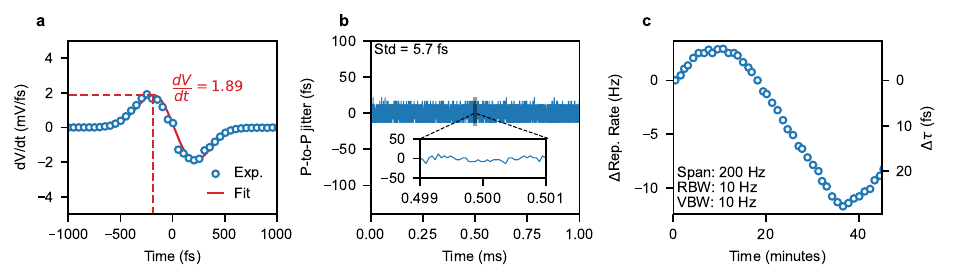}
\caption{\textbf{a,} The slope of the measured cross correlation trace shown in Fig.~\ref{Xcorr} (in voltage units), highlighting the maximum slope value. \textbf{b,} Recorded SHG (\SI{257}{\nano\meter}) pulse-train peak amplitudes at the point of maximum slope, normalized by the maximum slope in \textbf{a,} and offset by the mean peak amplitude; the inset shows a short section of the trace on an expanded timescale. \textbf{c,} Long-timescale repetition-rate drift of the laser, with the right axis indicating the equivalent cavity detuning \(\Delta \tau\), as measured from the spectrum analyser.}\label{Jitter}
\end{figure}

The cross-correlator described in Section~\ref{Supplementary SIC-based autocorrelation and jitter measurements} is used here, with the BBO crystal placed in the overlap position, to measure the pulse-to-pulse fluctuations in the relative arrival time between successive pump pulses \cite{Jiang2002-az}. On short time scales, these fluctuations affect the stability of the source, as the interaction depends on the repeated temporal overlap between the circulating pulse and the successive pump pulses. In our setup, this measurement includes both the intrinsic pulse-to-pulse timing jitter of the laser and any additional short-term path-length fluctuations introduced by the two arms of the cross-correlator, including the fibre and most of the free-space cavity delay line up to the first 550 nm separator. This measure is particularly relevant here, given that our cavity is free-running, meaning that it is not actively locked to the laser repetition rate, while the laser repetition rate itself is also not actively stabilized. The two beams after the BBO are blocked using an iris, allowing only the UV signal (at \(\sim\)\SI{257}{\nano\meter}) to pass through. An amplified silicon photodiode with a 150 MHz bandwidth, connected to a 1 GHz oscilloscope, is used to measure the signal for analysis. Relative timing fluctuations are mapped to the amplitude fluctuations of the measured UV signal. The sensitivity of this mapping is determined by the slope of the cross-correlation trace and is highest at its maximum slope. The recorded cross-correlation signal, shown in Fig.~\ref{Jitter}a, has an FWHM of 440 fs. To find the point of the highest slope, we fitted the cross-correlation signal to a Gaussian function and calculated its time derivative. In the experiment, the delay position is set to a point of maximum slope, and data are acquired over a 1 ms interval using an oscilloscope. The amplitudes of the pulse peaks were recorded using a 50 MHz low-pass electrical filter between the photodiode and the oscilloscope. The measured amplitude fluctuations were then normalized to the slope of the cross correlation trace at the operating point ($\mathrm{d}V/\mathrm{d}t =$ \SI{1.89}{\milli\volt\per\femto\second}) to obtain the corresponding timing fluctuation \cite{Mlynczak2014-tp}. The measured pulse-to-pulse timing fluctuations over a \SI{1}{\milli\second} are shown in Fig.~\ref{Jitter}(b). Each point represents the relative arrival-time change of one pulse with respect to the fixed operating point, i.e. the timing jitter from one pulse to the next on the scale of one repetition period \(\sim\)\SI{49}{\nano\second}. The RMS pulse-to-pulse timing jitter is then given by the standard deviation of fluctuations, which quantifies the shot-to-shot timing variation. The RMS pulse-to-pulse timing jitter over \SI{1}{\milli\second} was \SI{5.7}{\femto\second}. This value is much smaller than the pump pulse duration of \SI{320}{\femto\second}, corresponding to less than \SI{2}{\percent} of the pulse width. Therefore, the temporal overlap between successive pump pulses remains essentially unchanged from one pulse to the next, and timing jitter does not significantly affect the interaction on that time scale.

We also measured the long-timescale repetition-rate drift (Fig.~\ref{Jitter}c) of our laser using a spectrum analyser by recording one trace every 30~s with a 200~Hz span and both the RBW and VBW set to 10~Hz. Each trace required a sweep time of 5~s, and the measurement was carried out over 45~min. During this period, we observed a drift in the repetition rate with a peak-to-peak variation of about 15~Hz, which we attribute to fluctuations in the laboratory temperature and the laser repetition rate. This drift is equivalent to a cavity round-trip-time drift (cavity detuning) of approximately \(|\Delta \tau| = |\Delta f|/f_0^2 = 35.5~\mathrm{fs}\), which supports the difference between the fluctuations observed on long and short timescales.

\section{Hollow-core anti-resonant fibre: characterization}\label{Supplementary Hollow-core anti-resonant fiber}

\begin{figure}[tb]
\centering
\includegraphics[width=\textwidth]{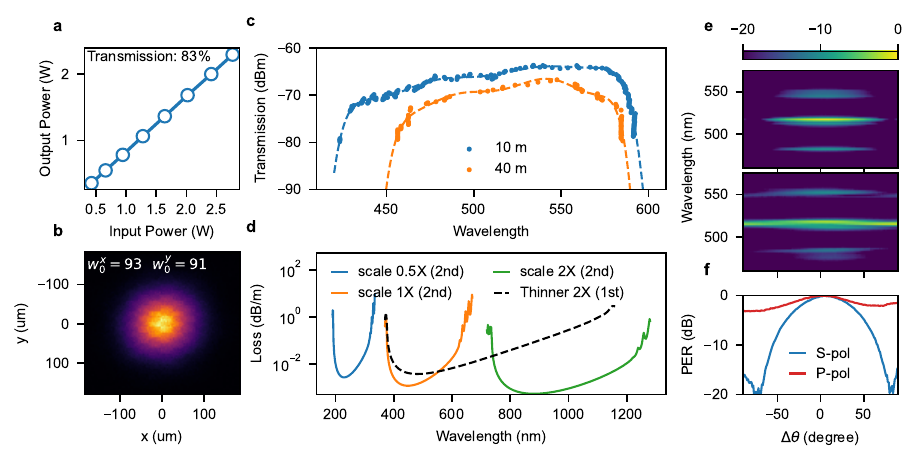}
\caption{\textbf{a,} 9 m fibre vacuum transmission. \textbf{b,} Pump near field image of the fundamental mode of the fibre measured with 10$\times$ microscope. \textbf{c,} Cut-back measurements of transmission in the second anti-resonance band for fibre lengths of 10 and 40 m. \textbf{d,} Simulation of the confinement losses, after ref.~\citenum{Vincetti2016-yw}, of the second anti-resonance bands with the same parameters (orange), scaled-up by a factor of 2 (green) and scaled-down by a factor of 0.5 (blue). \textbf{e,} Spectrum of the HOPO at a fixed intracavity delay position, measured from the reflection of the outcoupling window, as a function of the rotating polarizer (Rochon polarizer) offset angle with s- (top panel) and p-polarized pump pulses (bottom panel). \textbf{f,} Idler polarization extinction ratio curves as a function of polarizer angle. }\label{Fiber}
\end{figure}

In this section, we present the characterization of the fibre used in our HOPO. Initially, when the fibre was evacuated, the transmission through the entire length (9 m) of the fibre was measured at a pump repetition rate of 20.55 MHz. This was achieved by rotating HWP1 (the power control) prior to the fibre and recording the average power before and after it. The results, shown in Fig.~\ref{Fiber}a, indicate that the transmission is linear, from which the vacuum transmission of fibre is 83\%. The fibre loss are estimated from a cut-back measurement with different fibre lengths, as shown in Fig.~\ref{Fiber}c. The loss at 515 nm is $\sim0.08~ \mathrm{dB/m}$, resulting in a total loss of $0.08 \mathrm{~dB/m}\times 9\mathrm{~m}=0.72\mathrm{~dB}$ and leading to a maximal transmission through the fibre as $T_{\text{fibre}} = 10^{-0.72/10} \approx 0.85$. Thus, from the measured transmission in our HOPO setup, we estimate a pump coupling efficiency of $0.83/0.85= 0.976$ or 97.6\%. The near field beam profile of the ARF measured with a 10$\times$ microscope is depicted in Fig.~\ref{Fiber}b.

We model the confinement loss by using the empirical model of Vincetti in ref.~\citenum{Vincetti2016-yw} with the same nominal parameters as the ARF used in our experiment, as extracted from the SEM image shown in Fig.~1 of the main text with a core diameter of 26 \textmu m and an effective wall thickness of 348 nm. With these parameters, the second anti-resonance guidance band is centred in the visible range, as shown in Fig.~\ref{Fiber}d (orange line). By simply scaling the whole fibre by a factor of 2, we show that a larger fibre with twice the core diameter, twice the core-wall thickness and twice the inner capillary tube radii would provide guidance in near infrared from 800--1300~nm (green in Fig.~\ref{Fiber}d), while scaling down the fibre structure by a factor of 0.5, it would cover deep-ultraviolet. While our demonstration is centred on the visible and uses the second anti-resonance guidance band, we expect even broader guidance and tunability of the HOPO when using the first guidance band. The first guidance band of fibre with the same parameters as the one used in the experiments, but with half the thickness of the core-wall, is shown with a dashed line in Fig.~\ref{Fiber}d.

\textbf{Group-velocity mismatch and walk-off.} The same fibre model gives the group velocities of pump, signal and idler and hence the temporal walk-off accumulated along the fibre, which sets the effective interaction length for the parametric gain and the width of the delay window over which the circulating signal overlaps the pump. For the 26~\textmu m-core ARF filled with argon at 7.6~bar, the pump--signal (515~nm and 545~nm) group-velocity mismatch is 20--35~fs per metre depending on how the fibre's dispersion near the edge of its transmission window is modelled, i.e.\ 180--315~fs over the 9~m fibre, of the order of the 320~fs pump duration; the effective interaction length is therefore a fraction (0.5--0.8) of the physical length. A capillary model of the same core, which neglects the waveguide dispersion of the antiresonant cladding, gives only a few femtoseconds per metre for the pump--signal pair; the difference arises because the signal band lies at the long-wavelength edge of the transmission window, close to the fibre resonance, where the cladding contribution to the group index is largest.

\textbf{Polarization extinction ratio} (PER) measurements were conducted for the intracavity pump, signal, and idler beams using s- and p-polarized pump pulses. An additional HWP was used outside of the cavity to change the polarization of the pump at the fibre input, and a rotating polarizer followed by a spectrometer was used as a PER meter. At a fixed intracavity delay working position, the polarizer performs a full rotation while recording the spectrum, as shown in Fig.~\ref{Fiber}e. From the integrated power across the full band of the recorded spectra, we calculate the PER using the following
\begin{equation}
\mathrm{PER} = 10\log_{10}\left(\frac{P_{\max}}{P_{\min}}\right) .\label{eq1}
\end{equation}
The measurement is sensitive to the noise floor and represents a lower bound to PER. The measurement demonstrates that the polarization is preserved when the HOPO fibre is pumped with s-polarized pulses. This observation is likely attributed to the parallel alignment of the fibre coiling axis to the polarization axis of the input pulses. The PER for both s- and p-polarized pump pulses is illustrated in Fig.~\ref{Fiber}f. For s-polarized pumping, a PER above 20 dB is achieved, whereas for p-polarized pumping, the PER is limited to 3 dB. It is important to note that our measurement of the intracavity fields was performed during steady-state cavity oscillation at pump powers above threshold. Since the cavity and outcoupling optics were designed for operation with s-polarization, the lower PER for p-polarization cannot be fully and univocally attributed to intrinsic properties of ARF.

\section{Cavity loss characterization and build-up time}\label{Supplementary Cavity loss characterization and build-up time}

In this section, we describe the measurement technique used to estimate the intra-cavity round-trip loss for the resonating signal. The main sources of loss in the cavity come from reflections at the cavity mirrors, the efficiency of the combining edge filters, and the net transmission through the fibre, which includes both coupling back into the guided mode and propagation loss. These measurements were performed at a low repetition rate of \SI{20}{\kilo\hertz}, where successive pump pulses do not temporally overlap with the signal, i.e. the pump is not synchronous with the circulating signal in the cavity. 
In order to probe the cavity round-trip loss, we generate a broad spectrum in a single pass by using a high-energy pump pulse of \SI{700}{\nano\joule} and fill the ARF with argon at a pressure of $\sim$\SI{7}{\bar}. The broadband spectrum at the fibre output spanned the entire fibre transmission band, for exactly the same system as the HOPO demonstrated in the main text. A key benefit of this approach is that the single-pass broadband spectrum is already matched to the cavity at the fibre output end and is used to benchmark the cavity loss in situ.

We divide the cavity loss into two parts to isolate the contribution from the cavity optics with respect to the net fibre transmission. First part, starting from the fibre output (before L2 in Fig.~\ref{fig:Setup}), included the optical path to the first pump--signal edge filter. Spectral measurements were performed at the beginning and the end of this line. By comparing these spectra, the transmission through the cavity delay-line mirrors and the outcoupling window was determined, denoted as \(T(\lambda)\). For filtering optics, only their reflectivity is relevant since the signal is in reflection. The reflectivity of the first filter, denoted as \(R_1(\lambda)\), was obtained by measuring the reflected spectrum and comparing it to the incident spectrum. Since access to the reflected beam from the second filter (before L1 in Fig.~\ref{fig:Setup}) was not possible without blocking the input pump, its reflectivity \(R_2(\lambda)\) was estimated from its transmitted spectrum. Combining these contributions, the spectral transmission of the free-space cavity optics from the fibre output back to the fibre input is
\begin{equation}
T_{\mathrm{optics}}(\lambda)=R_1(\lambda)R_2(\lambda)T(\lambda).
\label{eq2}
\end{equation}
The second part of the cavity includes the coupling of the signal into the fibre and signal propagation loss through the fibre, by defining an effective fibre transmission \(T_{\mathrm{fibre}}(\lambda)\). The overall round-trip spectral transmission is then the following:
\begin{equation}
\zeta(\lambda)=T_{\mathrm{optics}}(\lambda)T_{\mathrm{fibre}}(\lambda).
\label{eq3}
\end{equation}

\begin{figure}[tb]
\centering
\includegraphics[width=\textwidth]{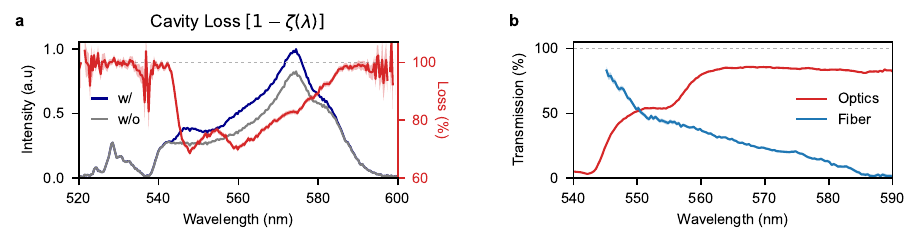}
\caption{\textbf{a,} Measured reflected spectrum from the outcoupling window, shown with and without the feedback signal, along with the estimated loss (in red) estimated from these two spectra. \textbf{b,} Transmission through the cavity and filters, calculated by comparing the fibre output spectrum before and after the cavity optics.}\label{Cavityloss}
\end{figure}

To estimate \(\zeta(\lambda)\) experimentally, we measured the spectrum, with and without the feedback signal, by using an outcoupling glass window (placed after L2 in Fig.~\ref{fig:Setup}). Let \(R_w(\lambda)\) denote the reflectivity of this window, and let \(S_{w/o}(\lambda)\) and \(S_{w/}(\lambda)\) be the reflected spectra measured without and with feedback, respectively. Without feedback, the measured signal is proportional to the spectral power directly reflected from the window, which serves as the reference. With feedback, the measured signal contains not only the single-pass contribution, but also the sequence of returned signals after successive cavity round-trips. At a repetition rate of \SI{20}{\kilo\hertz}, the pump pulse period (\SI{50}{\micro\second}) is much longer than the cavity round-trip time (\(\sim\)\SI{50}{\nano\second}), so a large number ($\sim10^3$) of cavity round-trips occur between two consecutive pump pulses. The measured spectral power, therefore, corresponds to the sum of many successive round-trip contributions from the same pulse and can be described by a geometric series with common ratio \(\zeta(\lambda)\),
\begin{equation}
S_{w/}(\lambda)\propto R_w(\lambda)S_0(\lambda)\left[1+\zeta(\lambda)+\zeta^2(\lambda)+\cdots\right].
\label{eq4}
\end{equation}
For \(\zeta(\lambda)<1\), this series converges to \(1/[1-\zeta(\lambda)]\), while without feedback one simply has \(S_{w/o}(\lambda)\propto R_w(\lambda)S_0(\lambda)\), and $S_0(\lambda)$ denoting the single-pass spectral power density. Taking the ratio of the two measurements, therefore, gives
\begin{equation}
\frac{S_{w/}(\lambda)}{S_{w/o}(\lambda)}=\frac{1}{1-\zeta(\lambda)},
\qquad
\zeta(\lambda)=1-\frac{S_{w/o}(\lambda)}{S_{w/}(\lambda)}.
\label{eq5}
\end{equation}
The cavity round-trip loss is therefore
\begin{equation}
\mathrm{Cavity~Loss}(\lambda)=1-\zeta(\lambda)=\frac{S_{w/o}(\lambda)}{S_{w/}(\lambda)}.
\label{eq6}
\end{equation}
Using Eq.~(\ref{eq6}), the wavelength-dependent round-trip loss for the resonating signal can be estimated directly from the spectrum reflected by the outcoupling window, measured with and without the signal feedback. Figure~\ref{Cavityloss}(a) shows the spectrum reflected from the window with and without feedback, together with the cavity loss estimated using this equation. The cavity loss varies between 70\% and 100\% over the wavelength range from \SI{540}{\nano\meter} to \SI{590}{\nano\meter}. At longer wavelengths, the loss is dominated by the fibre loss in the resonance band, whereas at shorter wavelengths, it is determined mainly by the filter edge. Although the nominal edge of the filter is \SI{550}{\nano\meter}, reflection levels of 30--40\% are still observed between \SI{542}{\nano\meter} and \SI{550}{\nano\meter}. Figure~\ref{Cavityloss}b shows the measured transmission through the cavity optics, including the reflectivity of the edge filters.

The measured cavity loss indicates that only a small fraction of the signal is required as feedback to sustain oscillation. This means that a large portion of the intracavity signal can be extracted using partial reflectors; e.g., we measured up to 10\% of the leak transmitted from the edge combiner (F1), provided the pump peak power is increased to maintain the gain--loss balance. Indeed, for a singly resonant oscillator the threshold pump energy scales with the round-trip transmission $T$ as $E_\mathrm{th} \propto \mathrm{arccosh}\left(1/\sqrt{T}\right)$ (ref.~\citenum{Marhic2007-jb}). 

We experimentally verified this law by inserting calibrated neutral-density filters (Thorlabs NDUV series, singly and stacked) into the feedback path at 7.6~bar, reducing the round-trip feedback in ten steps from the unattenuated cavity $T = 0.20$ to $4.5\times10^{-5}$. Here $T$ is the total round-trip transmission at the corresponding oscillating signal wavelength; the catalogue filter transmission multiplied by the measured cavity return fraction $\zeta(\lambda_s)$ of Fig.~\ref{Cavityloss}; the signal wavelength shifted from 545 to 550~nm over the different feedback conditions and the wavelength-dependent filter transmission was therefore evaluated separately for each point (Table~\ref{tab:threshold}). At each feedback level, the cavity delay was adjusted to obtain the minimum oscillation threshold. The measured threshold increased from \SI{732}{\milli\watt} to \SI{2561}{\milli\watt} of average input pump power at \SI{20.55}{\mega\hertz} (\SI{35.6}{\nano\joule} to \SI{125}{\nano\joule}, a factor of 3.5). Over a reduction of $T$ by nearly four orders of magnitude the thresholds follow $E_\mathrm{th} = A\,\mathrm{arccosh}(1/\sqrt{T})$: one-parameter fit constrained through the origin gives $A = 457.5\pm4.9$~mW (as shown in Fig.~3b of the main text); a two-parameter fit gives $426~\mathrm{mW}\cdot x + 123$~mW where $x=\mathrm{arccosh}(1/\sqrt{T})$. The fitted intercept is small compared with the 2.6~W threshold range and consistent with a small residual phase mismatch or a systematic offset in the estimated feedback fraction. The single fitted slope defines the effective nonlinearity, $\gamma_{\mathrm{eff}} P L = \mathrm{arccosh}(1/\sqrt{T})$ at threshold, giving $\gamma_{\mathrm{eff}}L = (1.586 \pm 0.019)\times10^{-5}~\mathrm{W}^{-1}$. The pump peak power was calculated from the measured average power (peak power taken as $0.88\,E/\tau$ for a 320~fs sech-shaped pulse at 20.55~MHz, i.e.\ $1.34\times10^{5}$~W of peak power). The uncertainty in $P_{\mathrm{th}}$, typically $\pm$13--16~mW, is set by the pump-power increment of the half-wave-plate scan used to determine the onset of oscillation. The uncertainty in $T$ was propagated from the uncertainty in the measured cavity return fraction $\zeta(\lambda_s)$ and the catalogue tolerance of the inserted ND filters. For the filter  contribution, a $\pm5\%$ tolerance in optical density was assumed, with the uncertainties of stacked filters combined in quadrature. The resulting uncertainty in $T$ increases from $\pm$0.04 to $\pm$0.22 in $\mathrm{arccosh}(1/\sqrt{T})$; these are the horizontal error bars of Fig.~3b of the main text. The additional group-delay dispersion introduced by the filters is estimated at only 60--120~fs$^2$ per pass, compared with a net round-trip group-delay dispersion of approximately $2.5\times10^{4}$~fs$^2$ at 7.6 bar inferred from the cavity-delay tuning slope (Eq.~(1) of the main text), and is therefore negligible.

\begin{table}[h!]
\centering
\caption{Supporting material for Fig.~3b of the main text. Threshold versus feedback at 7.6~bar. $T$ is the total round-trip transmission for the signal at each point's oscillating wavelength $\lambda_s$; $P_{th}$ is the threshold average pump power at the fibre output.}\label{tab:threshold}
\begin{tabular}{lcccc}
\hline
Filter & $T$ & $\mathrm{arccosh}(1/\sqrt{T})$ & $\lambda_s$ (nm) & $P_{th}$ (mW) \\
\hline
none & 0.198 & 1.45 & 545.2 & 732 \\
NDUV04 & 0.094 & 1.85 & 545.7 & 890 \\
NDUV06 & 0.075 & 1.97 & 547.1 & 976 \\
NDUV10 & 0.031 & 2.42 & 546.4 & 1195 \\
NDUV10+06 & $9.4\times10^{-3}$ & 3.02 & 548.2 & 1439 \\
NDUV20 & $3.9\times10^{-3}$ & 3.47 & 548.0 & 1561 \\
NDUV20+06 & $1.1\times10^{-3}$ & 4.08 & 548.6 & 1829 \\
NDUV20+10 & $5.0\times10^{-4}$ & 4.49 & 549.2 & 2049 \\
NDUV20+10+06 & $1.4\times10^{-4}$ & 5.13 & 549.7 & 2317 \\
NDUV40 & $4.5\times10^{-5}$ & 5.70 & 549.5 & 2561 \\
\hline
\end{tabular}
\end{table}

\textbf{Oscillating wavelength at threshold.} Across the series the signal wavelength at threshold moves away from the pump, from 545.2~nm without the filter to 549.5~nm at the lowest feedback (Table~\ref{tab:threshold}). The shift reflects the power dependence of the net gain spectrum---the nonlinear contribution to the phase matching at the higher pump power required at lower feedback, together with the wavelength dependence of the measured round-trip loss---and the two contributions are not separated here.

\begin{figure}[h!]
\centering
\includegraphics[width=0.95\textwidth]{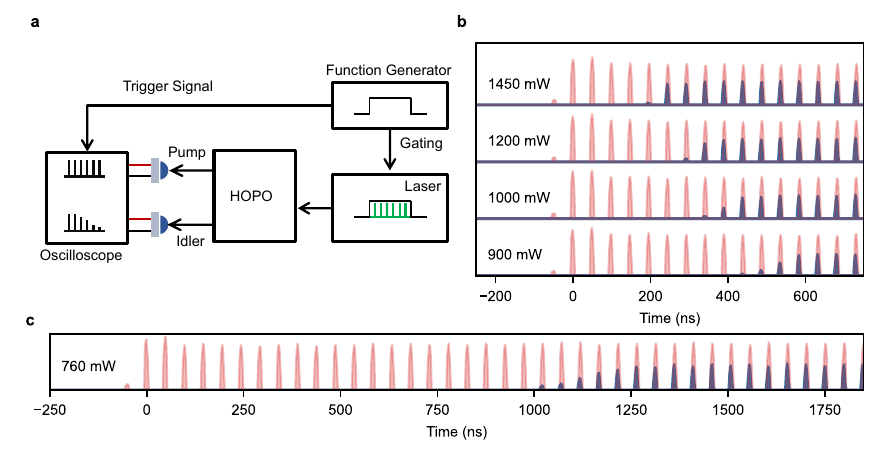}
\caption{\textbf{a,} Layout of the experimental method used to measure the idler build-up time. A TTL signal gates the laser and simultaneously triggers the oscilloscope to record both the pump and the generated idler. \textbf{b,} Simultaneous measure of pump (red) and idler (blue) pulse trains at different pump input powers above threshold, and \textbf{c,} just above the oscillation threshold of 0.73 W.}\label{Buildup}
\end{figure}

\textbf{Cavity build-up times} for the idler were measured at different pump powers, as shown in Fig.~1f of the main text. The experimental setup schematics used to characterize the build-up time are depicted in Fig.~\ref{Buildup}a and involved a function generator as the master clock to gate the pump laser emission and synchronize the oscilloscope recording of the idler pulse train. The pump laser is equipped with an AOM (External Modulator) at the output and controlled with a gate function to remotely enable or disable the laser output, effectively acting as a high-speed shutter. The gate function is a TTL signal with \SI{1}{\micro\second} width, sent from the function generator to the laser. This width is sufficient to allow 21 consecutive pulses to be emitted. The same TTL signal is sent to trigger the oscilloscope, enabling precise synchronization. The data capture window on the oscilloscope needs adjustment to account for the laser's gate response delay. Specifically, in our experiment, the laser takes \SI{0.8}{\micro\second} to initiate pulse emission after receiving the TTL signal, while the oscilloscope's response time is faster, just a few ns. To account for both the laser's response delay and the duration of the pump pulse burst of 21 pulses, the data capture window is centred and set to \SI{2}{\micro\second} width. This approach ensures that all pump pulses emitted by the laser are captured. 

Using two photodiodes, the pump and idler pulse trains are collected simultaneously on the oscilloscope. The resulting measurements are illustrated in Fig. \ref{Buildup}b. The output idler requires at most \SI{0.7}{\micro\second} to reach a steady state, which corresponds to around 15 consecutive pump pulses. This build-up time is measured at the 900-mW pump input power, but the build-up time can be faster, for example, at 1.45 W pump power, just 5 consecutive pump pulses are needed to reach a stable output, corresponding to a build-up time of $\sim$240~ns. To quantify the build-up near threshold, we increased the gate function duration to \SI{2}{\micro\second} and captured more pulses. As shown in Fig.~\ref{Buildup}c, we measured a build-up time of about 28 pulses to reach a stable output at a near threshold pump power of $760~\mathrm{mW}$, corresponding to approximately \SI{1.4}{\micro\second}.

\section{Single-pass dynamics}\label{Supplementary Single-pass dynamics}

\begin{figure}[h!]
\centering
\includegraphics[width=0.5\textwidth]{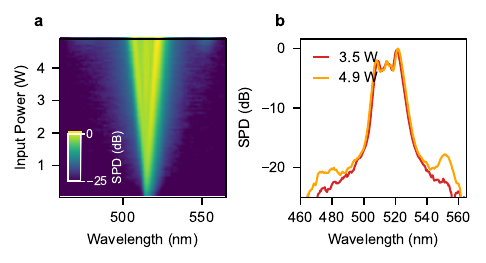}
\caption{\textbf{a,} Evolution of the fibre output spectrum with 7.6 bar of argon on a logarithmic scale
as a function of the input pump power at 20.55 MHz. \textbf{b,} Comparison of output spectra at two different pump powers.}\label{SPDyn}
\end{figure}

In this section, we show the results of single-pass dynamics characterization shown in Fig.~1c of the main text. For this experiment, the fibre was filled with argon to 7.6 bar, and the full spectrum was measured at varying average pump powers, with a repetition rate of 20.55 MHz. The spectral evolution as a function of pump power is depicted in Fig. \ref{SPDyn}a. The spectra of two selected slices from the spectral evolution map at different pump power levels are shown in Fig. \ref{SPDyn}b. Within the dynamic range of our spectrometer, the observed modulational instability sidebands — at around 550 nm and 480 nm — appear at a level 20 dB below the pump level only at a pump power of 4.9 W, corresponding to a pump pulse energy of 229 nJ.

\begin{figure}[t!]
\centering
\includegraphics[width=\textwidth]{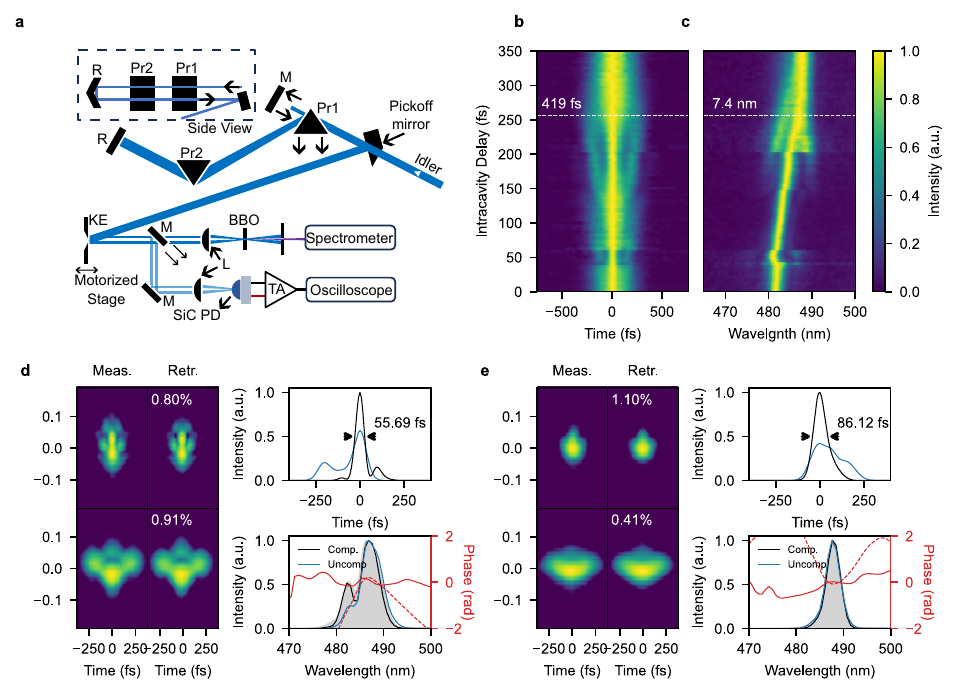}
\caption{\textbf{a,} Schematic of the prism compressor, Pr (Prism), M (Mirror), R (Retroreflector), KE (Knife Edge Mirror), L (Lens), and TA (Transimpedance Amplifier). Removing Pr1 allows the idler to bypass the prism compressor and propagate to the FROG. \textbf{b,} Autocorrelation map of the uncompressed idler pulse using the SiC photodiode, shown as a function of the intracavity delay. \textbf{c,} Corresponding spectral map. The dashed white line indicates the delay position at which the shortest compressed pulse is achieved. Measured and retrieved SHG FROG traces of the compressed and uncompressed idler at two different intracavity delay positions at 7.6 bar of argon; \textbf{d,} Shortest compressed pulse and \textbf{e,} A narrower-bandwidth idler at different cavity detuning. For each idler, the compressed pulse is shown in the top row and the uncompressed pulse in the bottom row. The measured and retrieved FROG traces are displayed on the left, and the retrieved temporal profile together with the measured/retrieved spectra and retrieved spectral phase are shown on the right. Good agreement between measurement and retrieval is obtained in both the temporal and spectral domains.}\label{PrismComp}
\end{figure}

\section{Idler temporal characterization setup} \label{Supplementary Idler temporal characterisation setup}

Here, we present the idler temporal characterization at different argon pressures in the fibre. The measurements performed at 7.6 bar of argon (the highest conversion in Fig.~2d of the main text) show that our oscillator generates positively chirped idler pulses at the output. The positive chirp is attributed to the fibre dispersion and the cavity optical path, including the transmissive optics. The spectral bandwidth of these pulses supports pulse durations as short as 45~fs. To verify the compressibility, we compensate for second-order dispersion with an external prism compressor. The compressor consists of a pair of SF10 prisms arranged in a double-pass configuration, with a 10 cm separation between their axes. Both prisms are mounted on manual linear stages to accurately tune the insertion lengths. The optimization for the shortest pulse duration is achieved by adjusting the insertion lengths of both prisms. For compressed pulse optimization, we use a home-built fast autocorrelator based on TPA in a SiC photodiode, enabling fast autocorrelation trace acquisition (lasting 5 seconds at 100 points per trace). The photodiode is connected to a low-noise transimpedance amplifier, and the amplifier's output is monitored on an oscilloscope for rapid voltage measurements. The optimized compressed pulses are fully characterized using SHG-FROG with a 10~\textmu m-thick BBO crystal. For efficient pre- and post-compression temporal characterization, the first prism is mounted on a magnetic base, allowing it to be easily removed when characterizing the uncompressed pulse. The layout of the characterization setup and the prism compressor is shown in Fig.~\ref{PrismComp}a. A D-shaped mirror is used to pick up the output from the prism compressor and direct it toward two edge mirrors, which spatially separate the beam into two replicas. These two beams are focused onto a BBO crystal using a thin focusing lens. The generated signal is emitted at an angle relative to the fundamental beam, enabling spatial separation. The M1 mirror is aligned so that, upon removal of the first prism, the beam is directed back to the pick-off mirror without passing through the prism compressor; hence, the HOPO uncompressed output is directly characterized. The characterization setup was used for both SHG FROG and the SiC-based autocorrelator. To use the SiC autocorrelator, a mirror mounted on a magnetic base was inserted after the spatial-separation mirrors to guide the beam towards the SiC photodiode.

\begin{figure}[t]
\centering
\includegraphics[width=\textwidth]{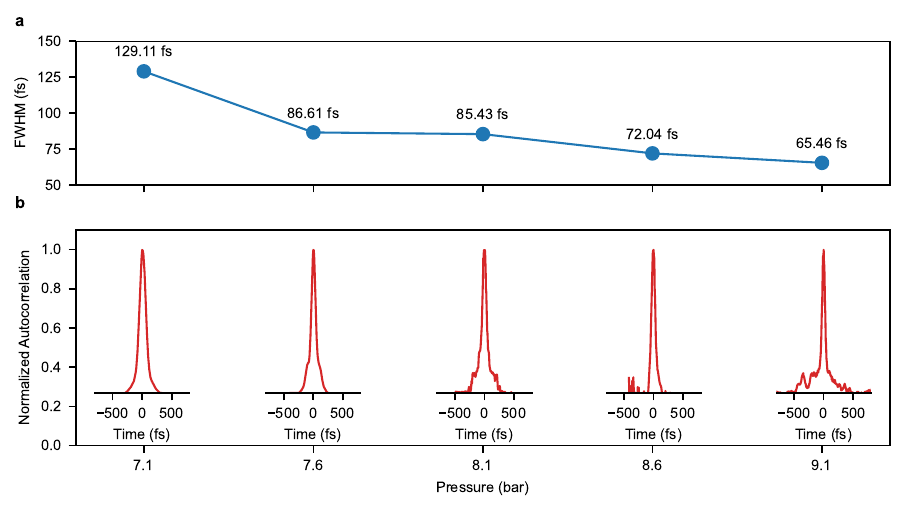}
\caption{\textbf{a,} Estimated full width at half maximum (FWHM) of the shortest idler pulses at different pressures; \textbf{b,} Autocorrelation traces of these pulses. SHG crystal was used at 7.1 and 7.6 bar, while a SiC photodiode was used at 8.1, 8.6, and 9.1 bars.}\label{IdlerTime_2}
\end{figure}

Initially, the HOPO idler pulses were characterized using only the SiC photodiode. This included scanning both the intracavity and autocorrelator delays to obtain autocorrelation traces at each intracavity delay setting. The autocorrelation map is shown in Fig.~\ref{PrismComp}b along with the corresponding spectral profiles of the idler pulses in Fig.~\ref{PrismComp}c. Figure~\ref{PrismComp}d,e presents four FROG traces and their retrievals measured at two different intracavity delay positions with and without the prism compressor. The two delay positions correspond to the widest and narrowest idler bandwidths just before reaching saturation (at 1.25 W pump input). The measured 56 fs pulse duration was achieved with a 7~nm idler bandwidth and 16.4\% conversion efficiency from the pump. This corresponds to a net compression factor of $\sim$6 relative to the input pump duration. Considering the energy conversion efficiency for the average power and pulse repetition rate results in an idler peak power at the same level as the pump peak power, at $\sim 157$ kW, compared to $\sim 168$ kW for the pump.

At higher pressures, the phase-matching bandwidth of the BBO crystal in the SHG FROG is not enough to cover the full idler band. Therefore, the SiC photodiode was used to measure the autocorrelation traces. Figure \ref{IdlerTime_2} shows the shortest autocorrelation traces recorded at each pressure, along with their corresponding FWHM values. At 7.6 bar, the ratio of the retrieved pulse duration to the FWHM of the autocorrelation is $55.7/86.6 \sim 0.64$. Applying this ratio, we estimate that at 9.1 bars the pulse duration reaches approximately $65.5 \times 0.64 \approx 42$~fs.

\begin{figure}[t]
\centering
\includegraphics[width=\textwidth]{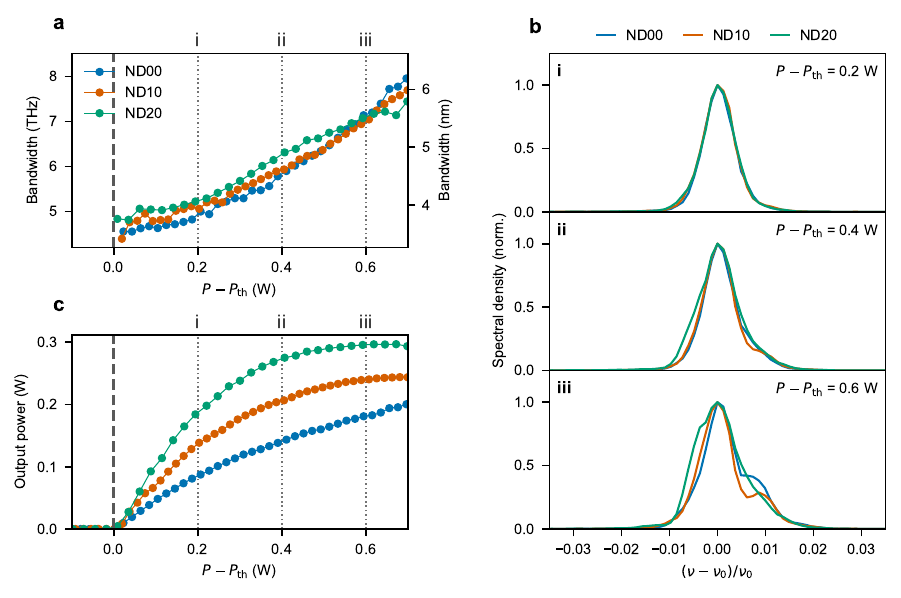}
\caption{Idler bandwidth and power as a function of the pump power above threshold for three feedback levels at 7.6~bar (ND00: $T = 20\%$; ND10: $T = 3.1\%$; ND20: $T = 0.39\%$), the cavity delay was fixed at the setting giving the minimum oscillation threshold. \textbf{a,} Spectral width (rms) of the idler line as a function of $P - P_{th}$; left axis in frequency, right axis in wavelength. \textbf{b,} Normalised idler spectra at $P - P_{th}$ = 0.2, 0.4 and 0.6~W (dotted lines i--iii in \textbf{a} and \textbf{c}) on a relative-frequency axis $(\nu-\nu_0)/\nu_0$. \textbf{c,} Idler output power against $P - P_{th}$; thresholds 0.74, 1.11 and 1.48~W.}\label{NDbandwidth}
\end{figure}

The effect of cavity loss on the idler spectral bandwidth was investigated using three round-trip signal transmissions at 7.6~bar, $T=20\%$, $3.1\%$, and $0.39\%$, corresponding to the unattenuated cavity and to NDUV10 and NDUV20 inserted in the feedback path, respectively. For each feedback level, the pump power was increased gradually while the cavity delay was scanned manually to identify the delay corresponding to the lowest oscillation threshold. Once this delay was found, it was fixed and the pump power was increased from below threshold to a maximum pump-power excess of approximately $P-P_{\mathrm{th}}=0.6$~W, while recording the idler spectrum at each pump-power step. The rms idler bandwidth as a function of $P-P_{\mathrm{th}}$ is shown in Fig.~\ref{NDbandwidth}a. At the same pump-power excess above threshold, the three feedback conditions exhibit similar spectral widths. The corresponding normalised spectra at $P-P_{\mathrm{th}}=0.2$, $0.4$, and $0.6$~W are plotted as a function of the relative frequency $(\nu-\nu_0)/\nu_0$ in Fig.~\ref{NDbandwidth}b and show similar shapes. The idler intracavity power is shown in Fig.~\ref{NDbandwidth}c. As the cavity loss is increased, the idler power rises more steeply with $P-P_{\mathrm{th}}$ and reaches saturation at smaller pump-power excess.

\end{appendices}
\end{document}